\documentclass[aps,prd,reprint,amsmath,amssymb,superscriptaddress,nofootinbib,longbibliography,floatfix]{revtex4-2}

\usepackage{graphicx}
\usepackage{xcolor}
\usepackage[colorlinks=true,linkcolor=blue,citecolor=blue,urlcolor=blue]{hyperref}

\newcommand{\tr}{\mathrm{tr}}
\newcommand{\Pin}{P_{1}}
\newcommand{\Pout}{P_{2}}
\newcommand{\zetaH}{\zeta_{\mathcal H}}

\begin{document}

\title{A perspective on the rainbow-ladder truncation's scale}

\author{Jiayin Kang}
\affiliation{School of Physics, Nankai University, Tianjin 300071, China}

\author{Zanbin Xing}
\affiliation{School of Physics, Nankai University, Tianjin 300071, China}

\author{Lei Chang}
\email{leichang@nankai.edu.cn}
\affiliation{School of Physics, Nankai University, Tianjin 300071, China}

\date{December 10, 2026}

\begin{abstract}
Based on the calculation of the gravitational form factors of the pion within the rainbow-ladder truncation, using a momentum-dependent interaction and a translationally invariant regularisation, we show that the scale of the rainbow-ladder truncation is naturally identified with the hadron scale, at which dressed valence quarks carry all of the hadron's momentum. This supports the physical picture that the hadron scale is the appropriate scale for comparing continuum Schwinger function methods calculations of hadron structure with experiment and lattice QCD.
\end{abstract}

\maketitle

\section{Introduction}
\label{sec:intro}

Within Continuum Schwinger function methods (CSMs), hadron structure is addressed within a single framework~\cite{Nguyen:2011jy,Chang:2013pq,Roberts:2021nhw,Ding:2022ows}.
A phenomenological interaction is introduced, characterised by only a few parameters, and employed as the sole interaction kernel; from it, the dressed-quark propagator, the meson Bethe--Salpeter amplitudes, and general quark-quark correlation functions, including the $\pi$--$\pi$ scattering amplitude, follow self-consistently. Form factors and structure functions are subsequently evaluated using those elements in a symmetry-preserving way.
When the rainbow-ladder (RL) truncation~\cite{Munczek:1994zz,Bender:1996bb,Maris:1997tm} is employed, together with the renormalisation constant in the kernel---which is permitted because the RL truncation ``abelianizes'' the gap equation and allows the renormalisation constants of the quark wave function and the quark-gluon vertex to be exchanged---every quantity obtained in this way turns out to be independent of the renormalisation point~\cite{Maris:1997tm,Maris:1999nt,Qin:2011dd}. This independence is advantageous for masses, decay constants, and elastic form factors.
For parton distribution functions (PDFs)~\cite{Collins:1981uw,Cui:2020tdf}, however, it gives rise to a difficulty: since these distributions are scale-dependent, one must ask which scale should be associated with a calculation of this type.
Without an answer to this question, a CSM distribution cannot be evolved, nor can it be compared with experimental data or lattice QCD results.

The prevailing answer is the hadron scale, $\zetaH$, at which the dressed valence quarks carry the whole momentum of the hadron~\cite{Jaffe:1980ti}. For the pion with isospin symmetry, the valence distribution at this scale is symmetric about $x=1/2$~\cite{Chang:2014lva,Ding:2019qlr,Cui:2019dwv,Wang:2025usl}. A framework for calculating this kind of distribution was supplied within RL truncation by Ref.~\cite{Chang:2014lva}. Besides the impulse-approximation term where the derivative operates on the quark propagator, the framework includes another term where the derivative operates on the meson Bethe--Salpeter amplitude; the latter was introduced to ensure that the constituent quarks carry the entire momentum. Its form was determined by making use of the property that a total derivative integrates to zero, and although it contributes momentum, it does not contribute quark number. While this idea has been widely applied, another interpretation has also been put forward. Employing RL truncation together with the dressed vertex for the quark operator, Ref.~\cite{Bednar:2018mtf} reached the conclusion that gluons hold 35\% of the pion's light-front momentum at a scale of $0.78\,\mathrm{GeV}$ (see also Ref.~\cite{Tandy:2023zio}).

We tackle this question here using the gravitational form factors (GFFs), \emph{i.e}.\ the matrix elements of the energy-momentum tensor (EMT) in a hadron state~\cite{Kobzarev:1962wt,Pagels:1966zza}; these GFFs characterise the distribution of the hadron's mass, momentum, pressure, and shear forces~\cite{Polyakov:2018zvc,Burkert:2023wzr}, while momentum fractions appear as their forward limits.
Because the pion~\cite{Nambu:1961tp,Munczek:1983dx,Dai:1990ap,Maris:1997hd} is simultaneously a quark+antiquark bound state and, in the chiral limit, the Nambu--Goldstone boson associated with dynamical chiral symmetry breaking, it offers the natural starting point: its GFFs obey exact constraints~\cite{Novikov:1980fa,Polyakov:1998ze}.
Lattice QCD has so far provided only one set of calculations of these GFFs at \(\zeta=2\,\mathrm{GeV}\)~\cite{Shanahan:2018pib,Hackett:2023nkr}, and attempts have been made to determine the pion's mass distribution empirically~\cite{Xu:2023bwv}.
We recently demonstrated that, within RL truncation, the graviton has to couple to the quark, to the interaction dressing the quark, and to the interaction binding the meson; when all three couplings are included, energy-momentum conservation and the soft-pion theorem are satisfied~\cite{Kang:2026zae}.
The identified interaction contributions therein correspond to those of the effective interaction in RL truncation rather than to the gluon field in the QCD Lagrangian, and no determination of the model's scale was made.
Using the momentum-dependent Qin--Chang interaction~\cite{Qin:2011dd} together with a translationally invariant regularisation, we compute these three contributions for the pion, and use them to identify that scale.

We find that the hadron scale is the scale of RL truncation. Three classes of contributions share the pion's momentum: the quark core, the gluon cloud, and the gluon bond. The cloud and the bond are not gluon-parton contributions: taken together, the cloud and the core weigh the momentum belonging to a dressed quark, while quark and antiquark share the bond; these three portions form the momentum of the constituent quark, the quasi-particle underpinning the CSM account of hadrons. Only via evolution do gluons and sea quarks subsequently emerge, and though the magnitude of the cloud plus bond approaches the 35\% reported in Ref.~\cite{Bednar:2018mtf}, its meaning differs. Since RL truncation carries no scale of its own, an external check becomes necessary: evolve the hadron-scale result up to $\zeta=2\,$GeV, then compare it with lattice QCD.

What the graviton perceives under RL truncation is explained in Sec.~\ref{sec:rl}, while Sec.~\ref{sec:results} describes where the momentum is located. The case for the scale is made in Sec.~\ref{sec:scale}; Sec.~\ref{sec:evolution} puts it to the test through evolution; and Sec.~\ref{sec:summary} provides a summary. The Appendices gather explicit equations together with parameters, the derivation of the momentum sum rule, the $Q^2$-dependence of the form factors, and numerical details.

\section{What the graviton sees in rainbow-ladder truncation}
\label{sec:rl}
\subsection{Formalism}
For two meson states having momenta $\Pin$ and $\Pout$, with $\Pin^2=\Pout^2=-m^2$, the EMT matrix element admits the decomposition~\cite{Polyakov:2018zvc,Xu:2023izo}
\begin{align}
\Lambda_{\mu\nu}={}&2P_\mu P_\nu\,A(Q^2)+\tfrac12\big(Q_\mu Q_\nu-Q^2\delta_{\mu\nu}\big)\,D(Q^2)\nonumber\\
&-2m^2\,\delta_{\mu\nu}\,\bar c(Q^2)\,,
\label{eq:def}
\end{align}
in which $P=\tfrac12(\Pin+\Pout)$ and $Q=\Pout-\Pin$.
Energy-momentum conservation demands
\begin{equation}
A(0)=\sum_j\langle x\rangle_j=1\,,\qquad \sum_j\bar c_j(Q^2)=0\,,
\label{eq:conservation}
\end{equation}
where $\langle x\rangle_j=A_j(0)$ denotes the momentum fraction carried by parton $j$.
Via the soft-pion theorem, $D(0)=-1$ holds for the pion in the chiral limit~\cite{Polyakov:2018zvc}. However, no identity constrains $D(0)$ at nonzero $m_\pi$.

Within RL truncation, one interaction kernel (formed from $\mathcal D_{\alpha\beta}\gamma_{\alpha}\otimes\gamma_\beta$, where $\mathcal D$ denotes an effective interaction merging effective charge, the dressed-gluon propagator and the quark--gluon vertex dressing) determines the dressed-quark propagator, $S$, along with the Bethe--Salpeter amplitude, $\Gamma$, and the $\pi$--$\pi$ scattering amplitude possessing two quark legs, $F$~\cite{Xing:2022mvk}. This feature is precisely what renders the truncation symmetry preserving~\cite{Munczek:1994zz,Bender:1996bb,Maris:1997tm}.
Ref.~\cite{Kang:2026zae} presents the equations together with the graviton couplings derived from them, so they are not repeated here.
In the present work, these are employed alongside the Qin--Chang interaction~\cite{Qin:2011dd} and Poincar\'e invariant regularisation (see Appendix~\ref{sec:eqs}).

\begin{figure*}[tb]
\centering\includegraphics{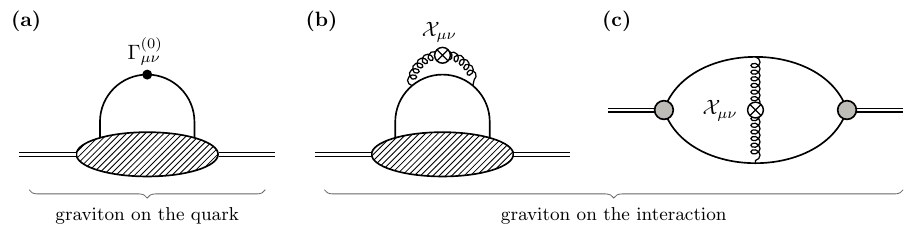}
\caption{\label{fig:diagrams}
Contributions to the meson's GFFs within RL truncation.
Graviton lines are not drawn. The tree-level quark--graviton vertex, $\Gamma^{(0)}$ of Eq.~\eqref{eq:tree}, is indicated by a black dot, whereas a crossed circle marks the graviton coupling to the interaction, $\mathcal X$, which includes its coupling at the two quark--interaction vertices.
(a) Quark core: the graviton is coupled to the quark, and the scattering amplitude $F$ (hatched ellipse) closes the diagram.
(b) Gluon cloud: the graviton is coupled to the interaction dressing the quark, and $F$ closes the diagram.
(c) Gluon bond: the graviton is coupled to the interaction binding the meson.
Mesons are denoted by double lines; dressed quarks by single lines; the RL interaction by curly lines; Bethe--Salpeter amplitudes by grey discs.}
\end{figure*}

A graviton couples to all energy and momentum, and that includes the energy and momentum carried by the interaction responsible for dressing the quark and binding the meson. Hence, as drawn in Fig.~\ref{fig:diagrams}, the matrix element consists of a sum of three contributions: (a) the graviton coupling to the quark via the tree-level vertex
\begin{equation}
i\Gamma^{(0)}_{\mu\nu}(k;Q)=Z_2\,i\gamma_\mu\,k_\nu-\delta_{\mu\nu}\big(Z_2\,i\gamma\cdot k+Z_4\,m\big)\,,
\label{eq:tree}
\end{equation}
(b) its coupling to the interaction within the quark self-energy, and (c) its coupling to the interaction in the ladder kernel. The graviton insertion on the effective interaction $\mathcal{D}$, which appears in both (b) and (c), takes the following form at $Q=0$:
\begin{equation}
\mathcal X_{\mu\nu;\alpha\beta}(\ell;0)=\ell_\nu\,\partial_{\ell_\mu}\mathcal D_{\alpha\beta}(\ell)-\delta_{\mu\nu}\,\mathcal D_{\alpha\beta}(\ell)\,.
\label{eq:zero}
\end{equation}
At $Q\neq0$, the gravitational Ward--Green--Takahashi identity (WGTI) for the quark--graviton vertex~\cite{Brout:1966oea} is preserved when $\mathcal X$ satisfies Eq.~\eqref{eq:wgti}, a condition that fixes only the longitudinal part of $\mathcal X$. Since the transverse part vanishes at $Q=0$, $A(0)$ remains unchanged; however, $D(0)$, as well as $A$ and $D$ at $Q^2>0$, can be altered.
The choice of $\mathcal X_{\mu\nu;\alpha\beta}$ is part of the model. Two solutions of this condition are provided herein, namely the Munczek-like (M) and Ball--Chiu-like (BC) insertions, both defined in Appendix~\ref{sec:eqs}, in analogy with the constructions of the fermion--gauge-boson vertex in Refs.~\cite{Munczek:1994zz} and \cite{Ball:1980ay}, respectively.

\emph{Three classes}. The contributions are labelled according to the diagram that produces them: \begin{equation}
X=X_{\rm core}+X_{\rm cloud}+X_{\rm bond}\,,\qquad X=A,\,D\,,
\label{eq:classes}
\end{equation} corresponding, in turn, to (a), (b), and (c), with summation carried out over both quark and antiquark lines.
At $Q=0$, up to $\delta_{\mu\nu}$ terms, each class has a direct meaning.
The core and the cloud together are $p_\nu\partial_{p_\mu}$ acting on the propagator of a dressed quark with momentum $p$; hence, they jointly weigh the full momentum of the dressed quark, which is shared between the quark line and the quark's own cloud.
The bond is the derivative of the Bethe--Salpeter amplitude with respect to the relative momentum.
These are, respectively, the propagator-derivative and amplitude-derivative terms of Ref.~\cite{Chang:2014lva}.
The three classes sum to $A(0)=1$ identically, as long as the regularisation is translationally invariant; if any one of them is omitted, the identity fails.
The derivation is given in Appendix~\ref{sec:forward}.
Terms containing $\delta_{\mu\nu}$ do not contribute to $A$ or $D$ but instead fix $\bar c$, which tests the conservation law, Eq.~\eqref{eq:conservation}.

\subsection{Results}
\label{sec:results}

\begin{table}[t]
\caption{\label{tab:zero}
Forward-limit values $A(0)$ for the pion, grouped according to the three classes in Eq.~\eqref{eq:classes}.
They have no dependence on the insertion.}
\begin{ruledtabular}
\begin{tabular}{lcccc}
 & core & cloud & bond & total \\ \hline
$A(0)$ & 0.665 & 0.303 & 0.031 & 0.9996
\end{tabular}
\end{ruledtabular}
\end{table}

\emph{Conservation}.
The momentum sum rule is satisfied to $0.0012$; this is quantified by $|A(0)/F(0)-1|$, where $F(0)$ denotes the charge obtained from the same amplitude. In $\bar c(0)$, the core contribution, $-0.669$, is cancelled by that of the cloud plus bond, $0.665$, leaving the sum $\bar c=\sum_j\bar c_j=-0.0045$. Consequently, the cancellation required by Eq.~\eqref{eq:conservation} is achieved to better than 1\%.

\emph{Momentum partition}. As shown in Table~\ref{tab:zero},  66.5\% of the pion momentum is carried by the quark core, 30.3\% by the gluon cloud, and 3.1\% by the gluon bond. The bond is an order of magnitude smaller than the cloud.

\emph{$D$-term}. For the pion, $D(0)=-0.985$, close to the chiral-limit value $-1$. The core contributes $-0.658$ and the interaction (cloud plus bond) $-0.327$. The soft-pion relation thus nearly holds for each piece separately: $A_{\rm core}(0)+D_{\rm core}(0)=0.007$, and the corresponding sum for cloud plus bond is $0.008$. The Munczek-like and Ball--Chiu-like insertions agree on these values to $10^{-3}$.

\emph{Model dependence}. RL truncation fixes the interaction the quarks exchange, but not how its energy and momentum are localised.
A transverse tensor distinguishes any two solutions of Eq.~\eqref{eq:wgti}. It is identically conserved, at $Q=0$ it carries no momentum,
and its leading non-vanishing difference enters at $\mathcal{O}(Q^2)$, which is precisely the order at which it contributes to $D(0)$.
Hence the momentum sum rule is blind to this difference, while the $D$-term, a stress measure, is sensitive to it.
Near the chiral limit, for the pion, the soft-pion theorem provides what is otherwise missing and drives the interaction piece of $D(0)$ to $-A_{\rm cloud+bond}(0)$, regardless of the insertion, up to corrections vanishing with $m_\pi$.
The agreement between the two insertions on the pion's $D(0)$ is thus a consequence of the soft-pion theorem near the chiral limit, not a general property far beyond this limit.
At $Q^2>0$, both $A$ and $D$ depend on the insertion: at $Q^2=1\,$GeV$^2$, the Munczek-like insertion gives $A=0.547$ and $D=-0.387$, whereas the Ball--Chiu-like insertion gives $A=0.472$ and $D=-0.199$ (Appendix~\ref{sec:qdep}).
We use the Munczek-like insertion for the main curves.

\section{The scale of rainbow-ladder truncation}
\label{sec:scale}

Section~\ref{sec:results} demonstrates that three classes of contributions share the meson's momentum under RL truncation. One may be inclined to interpret the core as the quarks, with both the cloud and the bond taken as the gluons. Under such an interpretation, gluons would carry one third of the pion's momentum at a scale left unspecified by the calculation. Our argument below is that this interpretation cannot be sustained.

Firstly, Fig.~\ref{fig:diagrams} shows curly lines that represent the RL interaction $\mathcal D$. This $\mathcal D$ is formed by combining the dressed-gluon propagator with the dressing of the quark--gluon vertex. These curly lines are not the gauge-dependent gluon field of QCD~\cite{Kang:2026zae}; in QCD, the momentum they carry would be shared among three components in QCD: the gluon field, the $gA$ component of the quark's kinetic EMT, and the sea quarks. The calculation, however, does not distinguish among these.

Secondly, how momentum is partitioned between a quark and its interaction is not observable. Diagrams (a) and (b), as demonstrated in Appendix~\ref{sec:forward}, jointly weigh the entire momentum of a dressed quark, namely the quark line along with its own cloud. The graviton couples to all energy and momentum, and asking whether it strikes the quark or its dressing has no measurable answer. This parallels a polaron: an electron in a crystal drags along a cloud of lattice distortion; because the cloud travels with it, the electron's effective mass exceeds its bare value, and the total momentum is shared between the two. The gluon cloud generates the dressed-quark mass function, $M(p^2)$. Incorporating the cloud's inertia into the quark via $S(p)$ while assigning its momentum somewhere else would be inconsistent.
The bond may be pictured as the emergent overlap between the gluon clouds of the two constituents.
When a meson consists of a quark and an antiquark having identical mass, charge conjugation splits it evenly between the pair.

Hence the core, the cloud, and the bond are three facets of the same objects, namely the constituent-quark quasi-particle. For the pion, every quasi-particle comprises its core, the cloud belonging to it, plus one-half of the bond, and it carries \begin{equation}
\frac{1}{2} A(0)=0.333+0.151+0.016=0.500
\label{eq:quasiparticle}
\end{equation} of the momentum. Every condition that a meson constituent has to satisfy is met by this assignment, whereas the core alone does not meet them all: (\emph{i}) the momentum sum rule, Eq.~\eqref{eq:conservation}, is exhausted by the quasi-particles; (\emph{ii}) since $\bar c_u=\bar c_{\bar d}$ through charge conjugation and their sum is zero, the EMT of every quasi-particle is conserved individually, whereas in the pion the core alone has $\bar c=-0.669$, owing to momentum exchange with the cloud and the bond; (\emph{iii}) each quasi-particle obeys the soft-pion relation up to $10^{-2}$ (Sec.~\ref{sec:results}); (\emph{iv}) charge, flavour, and quark number are all located on the core alone, none of them being carried by the cloud. Hence $F(0)=1$ follows for the electromagnetic form factor from the quark lines with no need for diagrams of type (b) and (c)~\cite{Xu:2023izo}, and, correspondingly, the bond term in Ref.~\cite{Chang:2014lva} contributes momentum but no quark number. A photon sees only the core, whereas a graviton sees the whole quasiparticle.
The pion serves here as the numerical example. The momentum sum rule and the assignment of the core, cloud, and bond to the constituent quarks hold generally for mesons in RL truncation. Equal sharing between the quark and the antiquark requires equal masses, so that charge conjugation applies, and the soft-pion relation is particular to the pion.

Descriptions of hadrons within CSMs rely on the following picture: the constituent quark, whose mass depends on momentum, is the quasiparticle from which hadrons are built~\cite{Roberts:2021nhw,Ding:2022ows}. Moreover, at the hadron scale, all properties of a given hadron are carried by such quasiparticles~\cite{Chang:2014lva,Xu:2023izo}. Accordingly, $\zetaH$, the hadron scale, is the scale of RL truncation. The quark GFFs of the meson at this scale are the totals,
\begin{equation}
A_q(Q^2;\zetaH)=A(Q^2)\,,\qquad D_q(Q^2;\zetaH)=D(Q^2)\,,
\label{eq:hadron-scale}
\end{equation}
and $\langle x\rangle_q^{\zetaH}=1$, with the dressed valence quark and antiquark sharing it equally. Hence, the hadron-scale distributions computed using the two terms of Ref.~\cite{Chang:2014lva} are consistent with the GFFs: the propagator-derivative term constitutes the core plus the cloud, while the amplitude-derivative term constitutes the bond. This interpretation contrasts with Ref.~\cite{Bednar:2018mtf}, where the corresponding contribution, 35\% of the pion's momentum, is read as belonging to gluon partons, and a scale of $0.78\,$GeV is assigned to the calculation. The two readings book the same RL contribution differently, and the RL calculation alone does not decide between them; the quasiparticle requirements (\emph{i})--(\emph{iv}) decide in favour of ours.

Such an identification amounts to an interpretation. It does not follow from RL truncation, since that approach involves no scale. It can be tested only from outside: one evolves starting from $\zetaH$ and then compares against outcomes obtained at larger scales. Below, $\zetaH$ is set by the gluon mass scale rather than by RL truncation, so the comparison in Sec.~\ref{sec:evolution} tests the argument rather than forming part of it.

\begin{figure*}[t]
\centering\includegraphics[width=\textwidth]{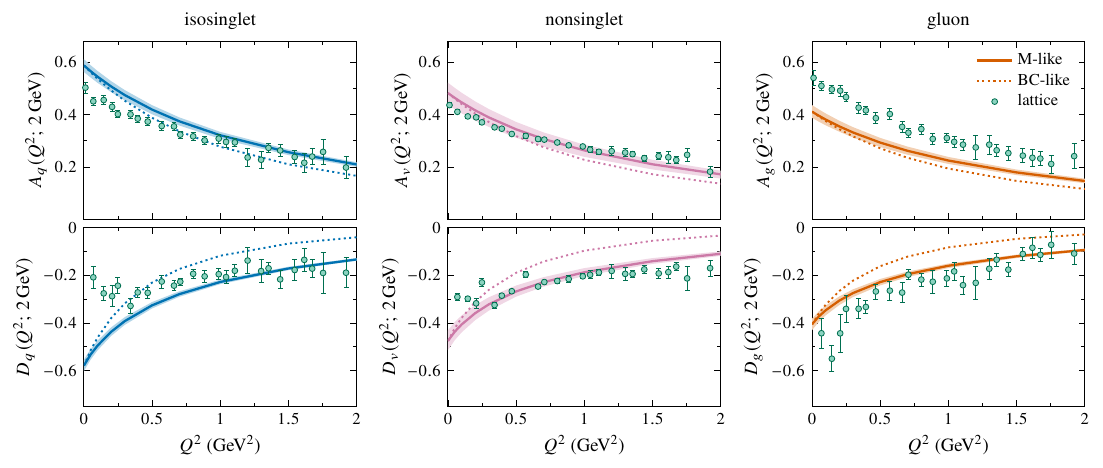}
\caption{\label{fig:evolved}
At $\zeta=2\,$GeV, pion GFFs are shown for all three lattice QCD channels: isosinglet ($u+d+s$), nonsinglet ($u+d-2s$), and gluon, ordered from left to right, with $A$ (top) and $D$ (bottom).
For this work, solid curves with bands correspond to the M-like insertion, evolved starting from the hadron scale by means of Eq.~\eqref{eq:evolution}; those bands represent $\zetaH\to(1\pm0.1)\zetaH$ alone.
The dotted curves show the BC-like insertion, central values.
The points are lattice QCD results at $m_\pi\approx170\,$MeV, read from the figures in Ref.~\cite{Hackett:2023nkr}.}
\end{figure*}

\section{Evolution and comparison with lattice QCD}
\label{sec:evolution}

Gluon and sea-quark partons appear only upon evolution from $\zetaH$. We use the all-orders scheme~\cite{Cui:2019dwv,Ding:2019qlr,Cui:2020dlm}, which integrates the one-loop DGLAP equations~\cite{Altarelli:1977zs} with the process-independent effective charge, $\hat\alpha$, and fixes $\zetaH=0.331\,$GeV by the gluon mass scale. Since only the valence quarks carry momentum at $\zetaH$, the $n_f=4$ solution has a closed form~\cite{Chang:2021vvx}:
\begin{subequations}
\label{eq:evolution}
\begin{align}
\langle2x\rangle_q&=\exp\Big[-\frac{8}{9\pi}\int_{\ln\zetaH^2}^{\ln\zeta^2}\!dt\,\hat\alpha(e^t)\Big]\,,\\
\langle x\rangle_{\rm sea}&=\frac{3}{7}+\frac{4}{7}\,\langle2x\rangle_q^{7/4}-\langle2x\rangle_q\,,\\
\langle x\rangle_{\rm glue}&=\frac{4}{7}\big(1-\langle2x\rangle_q^{7/4}\big)\,,
\end{align}
\end{subequations}
where $\langle2x\rangle_q$ is the momentum fraction of the valence quark and antiquark together, unity at $\zetaH$. At $\zeta=2\,$GeV, $\langle2x\rangle_q=0.483\pm0.04$, the error reflecting $\zetaH\to(1\pm0.1)\zetaH$~\cite{Ding:2019qlr}, close to the lattice value~\cite{Joo:2019bzr,Lu:2023yna}.

The isosinglet ($u+d+s$) and gluon fractions reported by lattice QCD~\cite{Hackett:2023nkr} correspond to $\langle x\rangle_S=\langle2x\rangle_q+\langle x\rangle_{\rm sea}=0.588\pm0.03$ and $\langle x\rangle_{\rm glue}=0.412\pm0.03$; with a flavour-symmetric sea, the nonsinglet ($u+d-2s$) equals $\langle2x\rangle_q$. Dropping the charm sea, absent from the lattice ensemble, would lower $\langle x\rangle_S$ to $0.562$. Since $T^q_{\mu\nu}$ and $T^g_{\mu\nu}$ renormalise independently of $Q^2$ and of the form factor read from them, $A_j$ and $D_j$ evolve alike. Only $A_j(0)$ is fixed at $\zetaH$ by the sum rule, $A_g(0;\zetaH)=0$. For $A$ at $Q^2>0$ and for $D$, we \emph{assume} Eq.~\eqref{eq:hadron-scale}, whence
\begin{equation}
X_j(Q^2;\zeta)=\langle x\rangle_j(\zeta)\,X(Q^2)\,,\qquad X=A,D\,,
\label{eq:evolved-ffs}
\end{equation}
with $\langle x\rangle_j$ the fractions above.

Figure~\ref{fig:evolved} compares our results with lattice QCD~\cite{Hackett:2023nkr}. They roughly agree in the nonsinglet channel, which does not mix with glue. In the isosinglet and gluon channels, however, the lattice places more momentum on glue: $A_g(0)=0.546\pm0.018$, against our $0.412\pm0.03$. That calculation uses a single ensemble at $m_\pi\approx170\,\mathrm{MeV}$. Other determinations give smaller glue fractions~\cite{Xu:2026mds}: $0.40\pm0.05$ from lattice QCD at the physical pion mass in the continuum limit~\cite{ExtendedTwistedMass:2024kjf}, $0.42\pm0.02$ from pion and kaon Drell--Yan data with the same evolution~\cite{Xu:2024nzp}, and $0.47\pm0.03$ from a global fit~\cite{Barry:2025wjx}. Our result agrees with the first two. For $D$, the comparison also involves the assumption $D_g(Q^2;\zetaH)=0$ and the insertion, so it does not test evolution: with the Munczek-like insertion, it shows the same pattern as $A$; with the Ball--Chiu-like insertion, agreement is poor.

\section{Summary and perspective}
\label{sec:summary}

By employing RL truncation alongside the momentum-dependent Qin--Chang interaction and Poincar\'e invariant regularisation, we calculated the pion GFFs, with the graviton coupled to the quark, to the interaction that dresses the quark, and to the interaction that binds the meson (Fig.~\ref{fig:diagrams}).
Energy-momentum conservation holds to better than 1\% in $\bar c$ and to $10^{-3}$ in the momentum sum rule.

This work's main claim concerns interpretation. Neither the cloud nor the bond is a gluon parton contribution. The total momentum of a constituent quark is weighed jointly by the graviton couplings to the core, to the cloud, and to the bond representing the overlap of clouds. The resulting quasiparticles each carry one half of the momentum, conserve their own EMT, and alone carry charge and flavour. Accordingly, the scale of RL truncation is the hadron scale, where constituent valence quarks carry all of the hadron's momentum, and this is consistent with earlier RL calculations of hadron-scale distributions using the two terms of Ref.~\cite{Chang:2014lva}. Only through evolution do gluons and sea quarks enter. At $\zeta=2\,$GeV, the valence quark and antiquark carry $0.483$ of the momentum, all quarks $0.588$, and the gluons $0.412$; if Eq.~\eqref{eq:hadron-scale} is assumed for $D$ as well, then the quark and gluon GFFs inherit the shape of the totals. The gluon fraction agrees with lattice QCD at the physical pion mass but is smaller than that of the single-ensemble calculation of Ref.~\cite{Hackett:2023nkr}.

The scale identification is an interpretation of RL truncation; it is not derived from QCD, and whether it carries over to truncations beyond RL, where the kernel is no longer determined solely by the rainbow self-energy, has yet to be demonstrated. Quantities protected by symmetry, namely $A(0)=1$ and the pion's $D(0)$ close to the chiral limit, are robust, whereas the $Q^2$-dependence of the pion form factors rests on the transverse piece of the graviton insertion; its comparison with lattice QCD is therefore model dependent. Looking forward, the same picture bears on generalised parton distributions (GPDs). The first Mellin moment of the pion's quark GPD combines $A_q$ with $D_q$. Consequently, any hadron-scale GPD obeying the momentum sum rule and polynomiality must incorporate counterparts of all three contributions appearing in Fig.~\ref{fig:diagrams}, rather than merely the graviton--quark coupling found in diagram (a). The evolution of such GPDs would then link the CSM description to measurements at the Electron-Ion Collider~\cite{Accardi:2012qut,Anderle:2021wcy} and lattice QCD.

\begin{acknowledgments}
Work supported by the National Natural Science Foundation of China (No.~12135007 and No.~W2641003).
\end{acknowledgments}

\appendix
\section{Equations and parameters}
\label{sec:eqs}

The equations of Ref.~\cite{Kang:2026zae} serve as our basis, employing the kernel $Z_2^2\,C_F\,\mathcal D_{\alpha\beta}$ (with $C_F=4/3$) together with Bethe--Salpeter amplitudes that are canonically normalised. Because $Z_2^2$ appears in this kernel, results remain independent of the renormalisation point (chosen here as $\zeta=19\,$GeV).
We adopt the interaction from Ref.~\cite{Qin:2011dd},
\begin{equation}
\mathcal G(s)=\frac{8\pi^2}{\omega^4}\,D\,e^{-s/\omega^2}+\mathcal G_{\rm UV}(s)\,,
\label{eq:qc}
\end{equation}
in which the first term provides infrared strength while the second, $\mathcal G_{\rm UV}$, replicates QCD's one-loop renormalisation-group behaviour. We use $\Lambda_{\rm QCD}=0.234\,$GeV and $N_f=4$ in $\mathcal G_{\rm UV}$.
For the pion, we set $\omega=0.5\,$GeV along with $\varsigma\equiv(D\omega)^{1/3}=0.820\,$GeV and, using Pauli--Villars regularisation, determine the current-quark mass, $m(\zeta=19\,{\rm GeV})=3.64\,$MeV, via $m_\pi=0.138\,$GeV; this yields $f_\pi=0.0928\,$GeV and, for the dressed-quark mass function at zero momentum, $M(0)=0.524\,$GeV.

Diagrams (a) and (b) in Fig.~\ref{fig:diagrams} yield, for the $u$-quark line, the contribution
\begin{align}
\Lambda^{(u)}_{\mu\nu}={}&-n_FN_c\int_k\tr_D\Big[\big(i\Gamma^{(0)}_{\mu\nu}+\Omega_{\mu\nu}\big)(k+P;Q)\nonumber\\
&\times S(k+\Pin)\,F(k)\,S(k+\Pout)\Big]\,,
\label{eq:line}
\end{align}
while the antiquark line produces an identical result.
For the self-energy, the insertion reads
\begin{equation}
\Omega_{\mu\nu}(k;Q)=Z_2^2\,C_F\int_q\mathcal X_{\mu\nu;\alpha\beta}(k-q;Q)\,\gamma_\alpha\,S(q)\,\gamma_\beta\,,
\label{eq:cloud}
\end{equation}
and for the ladder kernel, diagram (c), it takes the form
\begin{align}
\Lambda^{\mathcal K}_{\mu\nu}={}&-n_FN_c\,Z_2^2C_F\int_q\!\int_k\tr_D\Big[\bar\chi(q;-\Pout)\,\gamma_\alpha\,\chi(k;\Pin)\,\gamma_\beta\Big]\nonumber\\
&\times\mathcal X_{\mu\nu;\alpha\beta}(q-k;Q)\,,
\label{eq:bond}
\end{align}
where $\chi=S\,\Gamma\,S$ and its conjugate $\bar\chi$ denote the Bethe--Salpeter wave functions of the two mesons.

With $\ell_\pm=\ell\pm\tfrac12Q$, the WGTI for the quark--graviton vertex is ensured by requiring that the graviton insertion satisfy the following condition:
\begin{equation}
Q_\mu\,\mathcal X_{\mu\nu;\alpha\beta}(\ell;Q)=\mathcal D_{\alpha\beta}(\ell_+)\,\ell_{-\nu}-\mathcal D_{\alpha\beta}(\ell_-)\,\ell_{+\nu}\,,
\label{eq:wgti}
\end{equation}
from which the longitudinal component of $\mathcal X$ follows.
This result contains the $\delta_{\mu\nu}$ contributions that were omitted in Ref.~\cite{Kang:2026zae}.
These affect neither $A$ nor $D$, but they are needed for $\bar c$.
For the Munczek-like insertion, one has
\begin{align}
\mathcal X_{\mu\nu;\alpha\beta}(\ell;Q)={}&\ell_\nu\,\frac{\partial}{\partial\ell_\mu}\int_{-1/2}^{1/2}\!dz\,\mathcal D_{\alpha\beta}(\ell+zQ)\nonumber\\
&-\tfrac12\,\delta_{\mu\nu}\big[\mathcal D_{\alpha\beta}(\ell_+)+\mathcal D_{\alpha\beta}(\ell_-)\big]\,,
\label{eq:munczek}
\end{align}
and this expression reduces to Eq.~\eqref{eq:zero} when $Q=0$.
For the Ball--Chiu-like insertion, instead of integrating over $z$, one uses finite differences of the scalar functions contained in $\mathcal D_{\alpha\beta}$, multiplied by $2\ell_\mu$.
A shift of $D$ between the cloud and the bond can be produced by the transverse component of $\mathcal X$; in the pion, $D_{\rm cloud}+D_{\rm bond}$ is insensitive to it at $Q^2=0$, though not at $Q^2>0$.

\section{Momentum sum rule}
\label{sec:forward}

At $Q=0$, where $\Pin=\Pout=P$, the three diagrams in Fig.~\ref{fig:diagrams} sum to $\Lambda_{\mu\nu}=2P_\mu P_\nu$.
Here we demonstrate how to derive this result and identify the momentum weighed by each diagram.
We write $q_\pm=q\pm\tfrac12P$ for the quark momenta, with $q$ the relative momentum, and suppress the total momentum $P$ in the Bethe--Salpeter amplitudes $\Gamma(q)$, wave functions $\chi(q)=S(q_+)\Gamma(q)S(q_-)$ and their charge conjugates.
As in Appendix~\ref{sec:eqs}, $n_F=2$ and $N_c=3$ are the flavour and colour factors.

\emph{Diagrams (a) and (b)}.
The amplitude $F$ in Eq.~\eqref{eq:line} contains the sum of ladder exchanges.
Diagrams (a) and (b) together are therefore the triangle diagram with the dressed quark--graviton vertex, $\Gamma_{\mu\nu}$, which at $Q=0$ satisfies
\begin{align}
i\Gamma_{\mu\nu}(p)={}&i\Gamma^{(0)}_{\mu\nu}(p)+\Omega_{\mu\nu}(p)\nonumber\\
&-Z_2^2C_F\int_\ell\mathcal D_{\alpha\beta}(\ell)\,\gamma_\alpha\big[S\,i\Gamma_{\mu\nu}\,S\big](p-\ell)\,\gamma_\beta\,,
\label{eq:vertex}
\end{align}
whose solution satisfies the WGTI:
\begin{equation}
i\Gamma_{\mu\nu}(p)=p_\nu\,\partial_{p_\mu}S^{-1}(p)-\delta_{\mu\nu}\,S^{-1}(p)\,.
\label{eq:ward}
\end{equation}
To see how the momentum $p$ is shared between (a) and (b), consider the rainbow self-energy with the interaction momentum $\ell$ as the integration variable, $\Sigma(p)=Z_2^2C_F\int_\ell\mathcal D_{\alpha\beta}(\ell)\,\gamma_\alpha S(p-\ell)\gamma_\beta$, and split the weight as $p_\nu=(p-\ell)_\nu+\ell_\nu$.
In the $\ell_\nu$ part, $\partial_{p_\mu}$ acting on $S(p-\ell)$ equals $-\partial_{\ell_\mu}$; integrating by parts and using Eqs.~\eqref{eq:zero} and \eqref{eq:cloud}, one finds
\begin{align}
p_\nu\,\partial_{p_\mu}\Sigma(p)={}&Z_2^2C_F\int_\ell\mathcal D_{\alpha\beta}(\ell)\,\gamma_\alpha\big[(p-\ell)_\nu\,\partial_{p_\mu}S(p-\ell)\big]\gamma_\beta\nonumber\\
&+\Omega_{\mu\nu}(p)+2\,\delta_{\mu\nu}\,\Sigma(p)\,.
\label{eq:weight}
\end{align}
Up to $\delta_{\mu\nu}$ terms, the first term on the right is the integral in Eq.~\eqref{eq:vertex}: the graviton couples to the dressed quark inside the self-energy, which carries $p-\ell$.
The second is its coupling to the interaction, which carries $\ell$.
The quark inside the self-energy is itself dressed, so the same split applies to it in turn.
Upon iteration, all couplings to the quark line have the source $\Gamma^{(0)}_{\mu\nu}$, diagram (a), and all couplings to the interaction have the source $\Omega_{\mu\nu}$, diagram (b).
Hence (a) and (b) jointly weigh the full momentum $p$ of a dressed quark.

We now insert Eq.~\eqref{eq:ward} on both quark lines.
Since $S\,(\partial_{p_\mu}S^{-1})\,S=-\partial_{p_\mu}S$, the graviton acts on each propagator as $p_\nu\partial_{p_\mu}$, and the chain rule gives
\begin{equation}
\big[p_\nu\,\partial_{p_\mu}S(p)\big]_{p=q_\pm}=\big(P_\nu\,\partial_{P_\mu}+q_\nu\,\partial_{q_\mu}\big)S(q_\pm)\,.
\label{eq:chain}
\end{equation}
The $P$ derivative yields $P_\nu$ multiplied by the canonical normalisation condition, in which the ladder kernel does not appear because it is independent of $P$:
\begin{align}
2P_\mu=n_FN_c\int_q\tr_D\Big[&\bar\Gamma(q)\,\partial_{P_\mu}S(q_+)\,\Gamma(q)\,S(q_-)\nonumber\\
&+\bar\Gamma(q)\,S(q_+)\,\Gamma(q)\,\partial_{P_\mu}S(q_-)\Big]\,.
\label{eq:norm}
\end{align}
The $q$ derivative acts on the propagators but not on the amplitudes; integration by parts therefore moves it onto $\Gamma$ and $\bar\Gamma$, with a minus sign.
Altogether,
\begin{equation}
\Lambda^{\rm (a)+(b)}_{\mu\nu}=2P_\mu P_\nu-\mathcal B_{\mu\nu}+\delta_{\mu\nu}\,\mathcal J\,,
\label{eq:lines-forward}
\end{equation}
where
\begin{subequations}
\label{eq:BJ}
\begin{align}
\mathcal B_{\mu\nu}&=n_FN_c\int_q q_\nu\,\tr_D\big[\bar\chi\,\partial_{q_\mu}\Gamma+(\partial_{q_\mu}\bar\Gamma)\,\chi\big]\,,\\
\mathcal J&=n_FN_c\int_q\tr_D\big[\bar\Gamma\,S(q_+)\,\Gamma\,S(q_-)\big]\,.
\end{align}
\end{subequations}

\emph{Diagram (c)}.
In Eq.~\eqref{eq:bond}, the interaction carries $\ell=q-k$, so that $\ell_\nu\partial_{\ell_\mu}\mathcal D_{\alpha\beta}(\ell)=(q_\nu\partial_{q_\mu}+k_\nu\partial_{k_\mu})\mathcal D_{\alpha\beta}(q-k)$.
In the $q_\nu$ term, the $k$ integral is performed using the Bethe--Salpeter equation,
\begin{equation}
\Gamma(q)=-Z_2^2C_F\int_k\mathcal D_{\alpha\beta}(q-k)\,\gamma_\alpha\,\chi(k)\,\gamma_\beta\,;
\label{eq:bse}
\end{equation}
in the $k_\nu$ term, the $q$ integral is performed using the conjugate equation for $\bar\Gamma$.
The result is
\begin{equation}
\Lambda^{\mathcal K}_{\mu\nu}=\mathcal B_{\mu\nu}-\delta_{\mu\nu}\,\mathcal J\,.
\label{eq:bond-forward}
\end{equation}
Up to the $\delta_{\mu\nu}$ term, diagram (c) is thus the derivative of the Bethe--Salpeter amplitude with respect to the relative momentum.
The amplitude-derivative term of Ref.~\cite{Chang:2014lva} is accordingly the forward limit of the graviton coupling to the interaction that binds the meson.

Adding Eqs.~\eqref{eq:lines-forward} and \eqref{eq:bond-forward}, the amplitude derivatives and the $\delta_{\mu\nu}$ terms both cancel:
\begin{equation}
\Lambda_{\mu\nu}\big|_{Q=0}=2P_\mu P_\nu\,.
\label{eq:forward-sum}
\end{equation}
Comparison with Eq.~\eqref{eq:def} gives $A(0)=1$ and $\bar c(0)=0$.
In terms of the classes in Eq.~\eqref{eq:classes}, $A_{\rm bond}(0)$ is the coefficient of $2P_\mu P_\nu$ in $\mathcal B_{\mu\nu}$, and $A_{\rm core}(0)+A_{\rm cloud}(0)=1-A_{\rm bond}(0)$.
Besides the gap and Bethe--Salpeter equations, the derivation uses only shifts of the loop momenta and integrations by parts without surface terms; hence, the regularisation must be translationally invariant.

\section{Momentum dependence of the pion form factors}
\label{sec:qdep}

\begin{figure}[t]
\centering\includegraphics[width=\columnwidth]{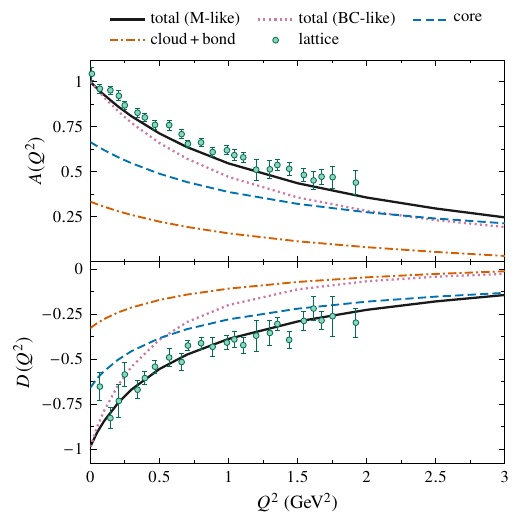}
\caption{\label{fig:pion}
Pion GFFs: $A(Q^2)$ (top panel) and $D(Q^2)$ (bottom panel).
M-like insertion, total: solid line; BC-like insertion, total: dotted line; quark core, diagram (a), shared by both: dashed line; gluon cloud plus bond, diagrams (b) and (c), M-like insertion: dot-dashed line.
For the totals, lattice QCD results are shown as points, at $m_\pi\approx170\,$MeV~\cite{Hackett:2023nkr}.}
\end{figure}

For $Q^2\le3\,$GeV$^2$, Fig.~\ref{fig:pion} shows the pion form factors; if not specified otherwise, the values correspond to the Munczek-like insertion. At $Q^2=1\,$GeV$^2$, $A=0.547$ and $D=-0.387$, and at $Q^2=3\,$GeV$^2$, $A=0.247$ and $D=-0.143$. At every $Q^2$, $|\bar c|$ stays below $0.008$; hence conservation continues beyond the forward limit. Away from $Q^2=0$, the pion form factors also depend on the insertion: at $Q^2=1\,$GeV$^2$, the Ball--Chiu-like insertion yields $A=0.472$ and $D=-0.199$, with the latter roughly half the Munczek-like value, even though the two agree on $D(0)$. With the Munczek-like insertion, the interaction portion of $A$ decreases from 33\% at $Q^2=0$ through 29\% at $1\,$GeV$^2$ to 13\% at $3\,$GeV$^2$: relative to the core, both the cloud and the bond are softer.

The totals are scale independent and can be compared directly with lattice QCD~\cite{Hackett:2023nkr}. With the Munczek-like insertion, $D$ agrees within $2\sigma$ at 23\ of 24\ points, whereas $A$ lies systematically below, by up to 16\%. This preference for the Munczek-like insertion is observed, not predicted by RL truncation.

\emph{Radii}.
We define $r_X^2=-6X'(0)/X(0)$ for $X=A$, $D$ and the electromagnetic form factor $F$ using the slopes at $Q^2=0$, then extract these quantities from cubic fits over $Q^2\le0.3\,$GeV$^2$.
Uncertainties are estimated from the largest variation among quadratic and cubic fits over $Q^2\le0.2$, $0.3$ and $0.5\,$GeV$^2$; since $r_D$ and $r_F$ grow when the window becomes narrower, these two are less reliable than $r_A$. For the pion,
\begin{equation}
\begin{aligned}
r_A&=0.43\pm0.01\,{\rm fm}\,,\\
r_D&=0.64\pm0.07\,{\rm fm}\,,\\
r_F&=0.65\pm0.05\,{\rm fm}\,,
\end{aligned}
\label{eq:radii}
\end{equation}
which should be compared with $r_A=0.41\,$fm and $r_D=0.61\,$fm obtained from the monopole fits in Ref.~\cite{Hackett:2023nkr}, as well as with the empirical charge radius $0.659\pm0.004\,$fm~\cite{ParticleDataGroup:2024cfk}.
With the Ball--Chiu-like insertion, one finds $r_A=0.46\pm0.01\,$fm and $r_D=0.76\pm0.07\,$fm, whereas $r_F$ remains unchanged because the graviton insertion gives no contribution to it.
Both cases satisfy the ordering $r_A<r_F$; by contrast, the ordering between $r_D$ and $r_F$ depends on the insertion.
When resolved into classes, the core yields $r_{A,\rm core}=0.41\,$fm while the cloud plus bond yields $r_{A,\rm cloud+bond}=0.46\,$fm.

\bibliographystyle{apsrev4-2}
\bibliography{refs}

\end{document}